# Regulating Deep-Fakes: Legal and Ethical Considerations

Authors

**Dr. Edvinas Meskys**
Attorney-at-law at Ellex (Vilnius) and the Head of Legal Department for the Baltics at the affiliate of one of the largest pharmaceutical companies in the world TEVA

**Aidas Liaudanskas,** M.Sc. (Cambridge)
Machine Learning Engineer at Fyusion, Inc. (San Francisco),

**Julija Kalpokiene**, LLM (Nottingham)
Attorney-at-law assistant at Konsus (Kaunas)

**Dr. Paulius Jurcys**, LL.M. (Harvard)
Founder of data privacy company Prifina (San Francisco), teaching fellow Berkman Klein Center for Internet & Society (CopyrightX), member of the ILA Committee on IP and Private International Law

**Abstract**

Deep Fakes have become a frequent buzzword. Deep fakes refer to face-swapping technologies that enable quick creation of fake images or videos which appear incredibly realistic. This paper explains the underlying technologies behind the creation of deep fakes and offers four categories of deep fakes (deep fake porn, political campaigns, deep fakes for commercial uses and creative deep fakes). The authors of this paper address ethical and regulatory implications for each of those four categories of deep fakes. Since the initial cases of deep fakes were for some malicious purposes (revenge porn and political campaigns), the authors highlight that this deep fakes - like many other technologies in the past - initially are confronted with fear; however, over time such technologies become widely adopted. The paper also touches upon the potential role of online content dissemination platforms and governments in addressing deep fakes. The paper also offers a positive future scenario as to how the democratization of AI could solve the currently highlighted ethical problems of deep fakes.

## Table of Contents

# I. Introduction

On Thursday, 29 September 2019, ZaoApp was introduced to iOS Store in China. Zao is a face-swapping app that uses clips from a great variety of films and TV shows, convincingly changing a character’s face by using selfies from the user’s phone.[1] The results were so exciting that within three days ZaoApp was the most downloaded app in China and the most successful adoption of the ‘deep-fake’ technology so far: a video can be generated in under eight seconds from one single photo, video clip or a GIF file. Soon after the release of ZaoApp, the biggest online payments operator Alipay which has approximately 1 billion active users released a warning that its users should ‘[r]est assured that no matter how sophisticated the current facial swapping technology is, it can not deceive our payment apps.’[2]

The technology behind deep fakes is rapidly improving. The democratisation of deep fakes through publicly available apps has raised a number of legal, social, and ethical questions. Is any legal intervention necessary? Or should deep fakes be banned completely? If regulators are to step in, what would be the most efficient way to steer how online communities create deep fakes? Should any obligations be imposed on platform operators?

[1] A Coleman, ‘Deepfake app causes fraud and privacy fears in China’ (BBC, 4 September 2019) <)https://www.bbc.com/news/technology-49570418> accessed 5 September 2019.

[2] L He et al., ‘New Chinese 'deepfake' face app backpedals after privacy backlash’ (CNN Business, 3 September 2019) <https://www.cnn.com/2019/09/03/tech/zao-app-deepfake-scli-intl/index.html?fbclid=IwAR3uCJi56LqFnb0Yl8tEeupD34i3Q5Jt-ef-14FPJGnnaiQRWJfVq5UOPkE> accessed 3 September 2019.

What is the role of intellectual property statutes and theories in addressing this novel phenomenon?

In order to answer these legal and ethical questions, we divided this article into four main sections. First, we begin with a short overview of the technology that is used to create deep fakes. The technical background helps to better understand the origins of and major stakeholders in this creative ecosystem as well as anticipate future trends of the technology. We then move on to discuss four categories of deep fakes: (a) deep fakes used for revenge porn; (b) political campaigns; (c) deep fakes as a tool to reduce costs in meaningful content, and (d) original and creative deep fakes. We analyse each of those categories of deep fakes through the lense of the most pertinent legal and ethical considerations. In the final section we move to explore two broader questions: whether deep fake detecting technology could help in fighting socially perilous deep fakes, and, if so, which of the stakeholders in the market should be entrusted to hold such detecting technology.

# II. The Technology Behind Deep Fakes

In academic literature the work closest to what later became known as deep fakes appears to be a paper by Thies et al. presented at the Conference on Computer Vision and Pattern Recognition in 2016.[3] They had created a way for one person (source) to control the facial expressions of another person (target) in a video by re-rendering the target video in a photo-realistic way. This process is illustrated in Figure 1 below. The breakthrough there was that the videos could be captured by any RGB camera.

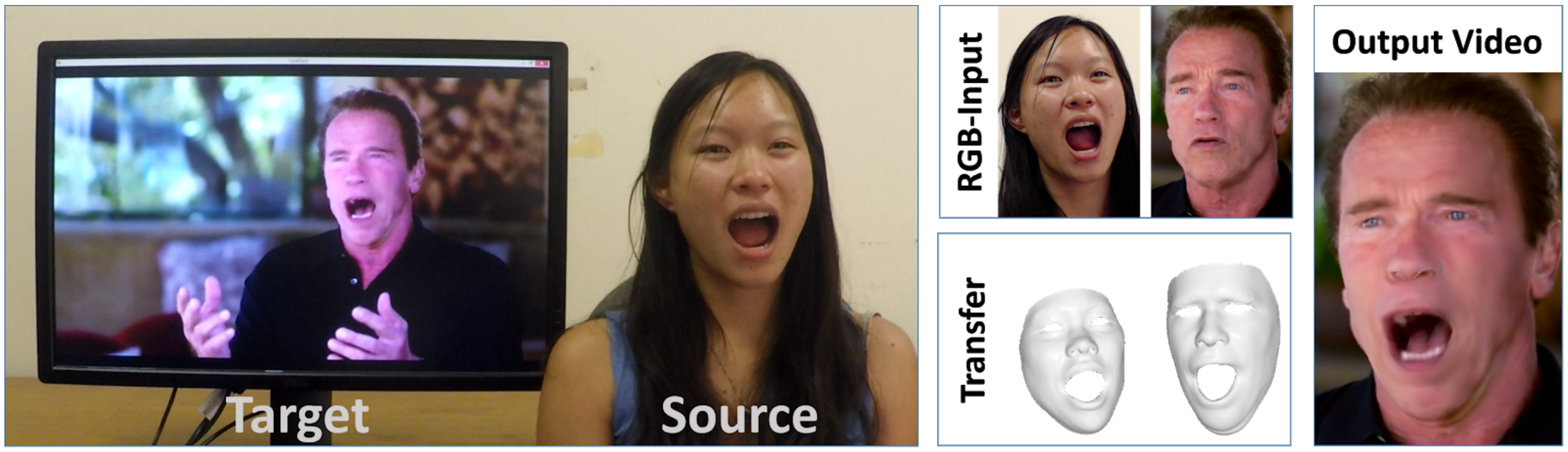

**Figure 1. Illustration of Face2Face method. Image credits: Thies et al.**

The creation of the term deep fake is attributed to a reddit user named ‘deepfakes’, who published several videos in which the faces of famous actresses were swapped onto porn videos in late 2017.[4] In January 2018, another redditor has created the FakeApp to make this easily accessible for everyone. The key difference between Face2Face and deep fakes is that the former changes the facial movements of the target whereas the latter only changes the texture (i.e., the visual features) of the face, keeping the original facial movements. Both methods first need to detect a face and facial landmarks (key points) in order to accomplish their tasks.

[3] J Thies et al., ‘Face2Face: Real-time Face Capture and Reenactment of RGB Videos’ (CVPS 2016, Las Vegas, June 2016) <https://www.cv-foundation.org/openaccess/content_cvpr_2016/papers/Thies_Face2Face_Real-Time_Face_CVPR_2016_paper.pdf> accessed 22 June 2019.

The very first FakeApp architectures used ideas from Generative Adversarial Networks (GANs)[5] or Autoencoders (AEs).[6] The key idea of GANs is to train two networks, generator and discriminator, together, where the generator tries to generate images that would fool the discriminator into believing they were rea. The key idea for Autoencoders is to have two networks, encoder and decoder, where the encoder tries to encode the input image as a small vector, and the decoder tries to decode this small vector into the original image.

These first attempts at deep fakes were pretty difficult to reproduce as they required tens of minutes of source video, hundreds of frames of target images, and many hours of expensive computing power. Recent works are becoming more data and compute efficient, e.g. the work of Zakharov et al.,[7] extend on the ideas of GANs and AEs and claim to be able to reanimate still images. I.e. their approach only needs one target image to be able to convincingly reanimate it. In the same vein, GANs and AEs can be used to fake one subject’s voice with the voice of another. In the next sections of this article, we will show the synergy between the academic research and quick adoption of the GANs technology in the mass market.

# III. Deep Fakes: Four Cases

The democratisation of GANs means that technologically unsophisticated actors are able to create a wide array of deep fakes. Those deep fakes could be highly creative and have significant educational and creative value. At the same time, there is plenty of evidence about attempts to create socially harmful deep fakes. From the historical point of view, image, voice and video editing tools have existed before. Deep fakes raise serious concerns because of their potential to blur the line between what is true and what is fake. Furthermore, the fact that deep fakes can instantly become ubiquitous on various social platforms requires conducting a more detailed analysis and discussion.

---

[4] E. g. B Goggin, ‘From porn to 'Game of Thrones': How deepfakes and realistic-looking fake videos hit it big’ (Business Insider, 23 June 2019) <https://www.businessinsider.com/deepfakes-explained-the-rise-of-fake-realistic-videos-online-2019-6?IR=T> accessed on 19 September 2019

[5] GoodFellow et. al, ‘Generative Adversarial Networks‘ (arXiv:1406.2661 [stat.ML], 10 June 2014) <https://arxiv.org/abs/1406.2661> accessed 16 September 2019

[6] Hinton et. al 1994, https://www.cs.toronto.edu/~hinton/absps/cvq.html.

[7] E Zakharov et al., ‘Few-Shot Adversarial Learning of Realistic Neural Talking Head Models’ (May 2019) Cornell University Computer Vision and Pattern Recognition (cs.CV) <https://arxiv.org/abs/1905.08233> accessed 22 September 2019; M Weisberger, ‘This Animated Mona Lisa Was Created by AI, and It Is Terrifying’ (Live Science, 27 May 2019) <https://www.livescience.com/65573-mona-lisa-deepfakes.html> accessed 22 September 2019; G Barber, ‘Deepfakes Are Getting Better, But They're Still Easy to Spot’ (Wired, 26 May 2019) <https://www.wired.com/story/deepfakes-getting-better-theyre-easy-spot/> accessed 22 September 2019

In order to address deep fakes from an ethical and regulatory point of view, we distinguish four main categories of deep fakes. The first two (revenge porn and political deep fakes) can be defined as “hard” cases; whereas deep fakes created in commercial or creative content are socially beneficial and thus raise less concerns. We address these four use-cases by discussing some real-world examples, highlighting their main advantages and major concerns as well as unintended consequences. We also provide a succinct assessment from an ethical and legal angle. The table below summarises the analysis of those four categories of deep fakes.

| | Examples | Advantages | Major Concerns | Unintended Consequences | Legal Responses |
|---|---|---|---|---|---|
| **Deep Fake Pornography (e.g., revenge porn)** | One’s face transferred onto porn actor’s naked body | Could mean opportunities to create more videos, if created with consent | Invasion into autonomy and sexual privacy; humiliation and abuse | Humiliation; exploitation; physical, mental or financial abuse of individuals or corporations | *Public law* (criminal law, administrative action)<br>*Private law* (torts) |
| **Political Campaigns** | Speeches of politicians, news reports, information about socially significant events | Could promote freedom of speech | Damage to reputation, distortion of democratic discourse, hostile governments, impact on election results | Eroding of trust in institutions; deepening social divisions and polarisation; damage to national security and international relations | *Public law* (constitutional law, administrative law, criminal law)<br>*Private law* (defamation, libel, slander, torts; copyright law) |
| **Reduction of Transaction Costs** | Translating video records into multiple languages | Facilitation of social interactions, creation of new business models | Ownership of IPRs to the content; privacy | Emergence of new data silos | *Private law*: contract and tort law |
| **Creative and Original Deep Fakes** | Nicolas Cage scenes, parody memes | Promotion of creativity and science, free speech | Ownership of IPRs, privacy | Bullying among children | *Private law* (fair use and copyright law, contract law, tort law)<br>*Public law*: constitutional law |

**Table 1. Taxonomy of deep fakes and their characteristics**

## (a) Deep Fake Pornography

The very first use case of GANs was to create deep-fake sex videos; in particular, revenge porn and celebrity deep fakes. Revenge porn refers to sexually explicit material which is created and widely disseminated to humiliate, threaten or make other harm to a person, who has broken off the relationship.[8] Lately, revenge porn expanded to similar deep fake sex videos where nonconsensual pornographic deep fakes are distributed by hackers or anyone seeking financial gain or notoriety rather than revenge for the lost relations.[9] Another category of deep fake sex content refers to face-swapped celebrity porn where celebrity images are superimposed on the bodies of individuals engaged in sexual acts. Among the first deep fake sex content are featuring such famous actresses as Scarlett Johannsson and Gal Gadot. Yet anyone could be a victim of having his or her face superimposed onto the bodies of porn stars engaged in sexual acts.[10]

From the ethical and normative perspective, deep fake sex videos first and foremost are seen as a new form of sexual privacy invasion.[11] Sexual privacy serves an invaluable function in the society: it facilitates identity development, intimacy and equality.[12] Furthermore, sexual privacy forms one of the cornerstone pillars of human agency and autonomy. Deep fake sex videos have additional negative ramifications. In particular, revenge porn could oftentimes be one aspect of sexual humiliation and exploitation,[13] physical,[14] mental[15] or financial abuse of individuals.[16] Revenge porn and deep fake sex videos could be witnessed also in corporations as a tool for sexual exploitation or workplace discrimination.[17]

Violation of above-mentioned ethical and legal values is a strong case to address deep fake pornography by public law instruments, mainly, criminal and administrative laws. Given the technological nature of deep fake pornography, three major issues could arise in legal practice. First, it may be difficult to identify the victim. Differently from porn videos, deep fake pornography involves three (not two) individuals: the person(s) whose body is truthfully being represented and the person whose face has been added by AI. In either case, none of the individuals concerned had given consent; and therefore both could raise claims in relation to the violation of self-image rights. In jurisdictions where pornography is protected by copyright, authors of the movie may raise claims related to the modification of the video.

---

[8] DK Citron, MA Franks, ‘Criminalizing Revenge Porn’ (2014) 49(2) Wake Forest Law Review 345.

[9] P Hayward, A Rahn, ‘Opening Pandora's Box: pleasure, consent and consequence in the production and circulation of celebrity sex videos’ (2015) 2(1) Porn Studies 49.

[10] K Melville, ‘The insidious rise of deepfake porn videos — and one woman who won't be silenced’ (ABC News, 30 August 2019) <https://www.abc.net.au/news/2019-08-30/deepfake-revenge-porn-noelle-martin-story-of-image-based-abuse/11437774> accessed 1 September 2019

[11] DK Citron, ‘Sexual Privacy’, (2019) 128 Yale Law Journal 1870, 1878.

[12] Ibid.

[13] R Chesney, DK Citron, ‘Deep Fakes: A Looming Challenge for Privacy, Democracy, and National Security’ (2019) 107 California Law Review 1, 17.

[14] AL Cecil, *‘Taking Back the Internet: Imposing Civil Liability on Interactive Computer Services in an Attempt to Provide an Adequate Remedy to Victims of Nonconsensual Pornography’* (Washington and Lee Law Review, 2014) (available at: https://scholarlycommons.law.wlu.edu/cgi/viewcontent.cgi?article=4431&context=wlulr).

[15] E Rackley, C McGylnn, *‘Image Based Sexual Abuse’* (Erika Rackley & Clare McGylnn, "Image Based Sexual Abuse" (Oxford Journal of Legal Studies, 2017).

[16] A Robertson, ‘*Virginia’s ‘revenge porn’ laws now officially cover deepfakes’,* (The Verge, Sep 1, 2019) (available at: https://www.theverge.com/2019/7/1/20677800/virginia-revenge-porn-deepfakes-nonconsensual-photos-videos-ba n-goes-into-effect. Since 2014, Virginia has banned spreading nude images or video “with the intent to coerce, harass, or intimidate” another person. The amendment clarifies that this includes “a falsely created videographic or still image” — which could refer to “deepfakes” video but also Photoshopped images or otherwise faked footage. Violating the rule is carries up to 12 months in prison and up to $2,500 in fines.

[17] DK Citron, ‘*Revenge porn’ should be a crime’* (CNN Opinion, 2013). According to the author, some companies of searching for potential sources of bad publicity of their candidates, therefore many victims of revenge porn have lost their jobs and found themselves effectively unhirable.

Second challenge relates to the identification of the wrongdoer: is it the person who created the original video, created deep fake, or uploaded it to the site and distributed online? The situations may vary depending on whether the person creating the original and the deep fake video and the person uploading and distributing the deep fake is not the same. Besides, the potential defendant is likely to argue that one cannot sue someone for exposing the intimate details of someone’s life when it is not that person’s personal life that is in fact being exposed.[18]

Third, it may be challenging to impose the liability creating, distributing and storing deep fake sex content. Online platforms hosting such content may be not able or willing to react to the requests to remove the content. Should the court order be necessary? The plaintiff may also face jurisdictional and choice of law hurdles.

Revenge porn is arguably the worst variation of deep-fakes as it involves explicit content without the victim’s consent and creates the most humiliating result. The social reaction to deep fake sex content has not been so hostile. With regard to revenge porn, some may argue that the victim should have allowed a nude video to be taken at the first place.[19] More generally, although deep fake porn is privacy-intrusive and could be deemed as violating public policy and immoral, a great number of online community is rather indifferent. This can be explained by several behavioral insights. First, people suffer from information or confirmation bias, which suggests that as long as an individual gets some pleasure and there is no threat to personal rights, property or reputation, the individual is not against them. Second, in the case of celebrity deep fakes, people see what they want to be true, i.e., celebrity rather than the person on whose face celebrity’s face is superimposed (desirability bias).[20]

## (b) Deep Fakes in Political Campaigns

On April 17, 2018 BuzzFeed published deep-faked video of President Obama[21] to demonstrate how easy it is to put words in someone else’s mounts. In that video, President Obama was speaking his own voice and “mimicking” the video creator’s words, some of which were unlikely to be said by the real Obama. Deep fakes can have profound negative consequences to democracies: deep-faked news reports could be aimed at targeting the reputation of certain individuals, portray fake events (e.g., faked terrorist attack) or impact such democratic processes as electoral campaigns[22] or other socially significant events.[23] Deep fakes may be used as catalyst to erode trust in political institutions, deepen division among social groups. If used by hostile governments, deep-fakes could even pose threats to national security or impair international relations.

---

[18] EM Ellis, *‘People Can Put Your Face on Porn—and the Law Can't Help You’, (available at: https://www.wired.com/story/face-swap-porn-legal-limbo).*

[19] S Bates, ‘*“Stripped”: An Analysis of Revenge Porn Victims’ Lives after Victimization’,* P. 18, 2012 (available at: https://summit.sfu.ca/item/15668).

[20] This term is used in M Rasser, *Why Are Deepfakes So Effective? It’s because we often want them to be true’* (available at: https://blogs.scientificamerican.com/observations/why-are-deepfakes-so-effective).

[21] BuzzFeedVideo, ‘You Won’t Believe What Obama Says In This Video!’ (17 April 2018) <https://www.youtube.com/watch?v=cQ54GDm1eL0> accessed on 31 August 2019; C Silverman, ‘Barack Obama-Jordan Peele Video’ BuzzFeed (17 April 2018) <https://www.buzzfeed.com/craigsilverman/obama-jordan-peele-deepfake-video-debunk-buzzfeed> accessed 7 September 2019.

From the normative perspective, finding an efficient response to deep fakes used to affect political processes is especially challenging. Certain sanctions for disseminating false information could be imposed in criminal laws. However, granting excessive “censorship” rights to administrative agencies could be challenged as an unconstitutional restriction of the freedom of speech. It may be argued that the “market” will be able to react to the realities of fake news in the political sphere.[24] Arguably, politicians whose images are used in creating defamatory or false deep-fakes could seek remedies entrenched in tort laws or copyright law. The problem with this argument is that it does not provide efficient remedies to clean-up the detrimental consequences caused by videos that have become viral.

The danger of deepfakes is that technology enables one to present to others an alternative reality presenting people saying and doing things they never did, thus deceiving an unaware public. This makes an old age saying seeing is believing no longer valid.[25] The problem with deep fakes is that their impact is hard to measure. In fact statistics showing how many viewers viewed or shared a deep fake may not reveal the real impact to those viewed. Some authors suggest that fake news (including deep fakes) shared on social media tend to have a stronger effect than ordinary political campaigns.[26] Another recent finding suggests that (i) people overestimate their ability to separate the truth from false, (ii) that people overestimate political news that are in line with their beliefs and discount news which are contrary to their beliefs.[27] In the post-truth political environment, this translates into the trend of political communication where the crucial concern becomes not what is moral, ethical or factual, but what works.

---

[22] R. Green, ‘Counterfeit Campaign Speech` (2019) 70 Hastings Law Journal 1445, 1457.

[23] B J Siekierski, ‘Deep Fakes: What Can Be Done About Synthetic Audio and Video?’ (Publication No. 2019-11-E, 8 April 2019) Economics, Resources and International Affairs Division Parliamentary Information and Research Service Library of Parliament, Ottawa, Canada, 2019).

[24] R Chesney, DK Citron, ‘Deep Fakes: A Looming Challenge for Privacy, Democracy, and National Security’ (2019) 107 California Law Review 1, 34-35.

[25] T Halper, ‘Lying and the First Amendment’ (2018) 7(2) BrJAmLegStudies 401, 404.

[26] D MJ Lazer et al., ‘The science of fake news’ (9 March 2018) 359(6380) Science 1094.

[27] M Thaler, The “Fake News” Effect: An Experiment on Motivated Reasoning and Trust in News (unpublished paper dated May 28, 2019), at p. 29 https://scholar.harvard.edu/files/mthaler/files/mthaler_fake-news-effect.pdf.

## (c) Commercial Uses of Deep Fakes

Sdf Deep fakes can also have significant positive uses for commercial and social purposes. For instance, CereProc[28] is a corporation which uses deep fake technology to create voices for people who lose their from disease. Similarly, GAN technology could mean significant cost and time savings in creating artificial videos. Even nowadays, video production today is highly unscalable: it is a physical process involving many cameras, many studios and many actors. With GAN technologies, synthetic videos can be produced at ten percent of a regular cost.[29] The most notable illustration is a video of David Beckham recorded in Enghlish where which aims to raise awareness about Malaria Must Die initiative. Beckham’s face and voice was deep-faked to enable him to “speak” in nine languages.[30]

Beckham’s example of creating synthetic videos illustrates that deep fake technology has enormous beneficial potential in commercial applications. Creation of video content will become way cheaper and will undoubtedly facilitate a wave of new business models and also facilitate new forms of communication. One possible unintended consequence could be the emergence of “deep fake data silos” on the internet which control how deep fakes are created or disseminated.

Commercial uses of deep fakes are socially beneficial as long as deep fake technologies are used for lawful purposes. There may nonetheless be situations where the content is created without getting the necessary right-holder’s consent. In such cases, the suffering party should be able to rely on the wide array of traditional legal concepts and theories in contract or tort law. Furthermore, in situations where there is disagreement as to the legal ownership of the new content created using GAN technologies, parties should be able to rely on the existing rules on initial ownership or work-made-for-hire doctrine.

## (d) Creative Deep Fakes

Face-swapping technology is here to stay. After the hype of using deep fakes in pornographic settings, online community picked up another - more fascinating - occupation: to face-swap images of Nicolas Cage to widely known scenes of the most popular movies.[31] YouTube is now full with clips of Nicolas Cage appearing as Indiana Jones, James Bond, Lois Lane, Miley Cyrus, or Loki in Thor.[32] Many of those scenes are incredibly real, created by unsophisticated individuals who were making this for pure fun.[33]

---

[28] https://www.cereproc.com.

[29] Mike Butcher, ‘The startup behind that deep-fake David Beckham video just raised $3’, available at: https://techcrunch.com/2019/04/25/the-startup-behind-that-deep-fake-david-beckham-video-just-raised-3m/ (last viewed 6 September, 2019).

[30] The video is available at: https://youtu.be/QiiSAvKJIHo (last viewed 6 September, 2019).

[31] https://news.avclub.com/these-maniacs-will-not-stop-until-nic-cage-is-in-every-1829302082

[32] For some short snippets, see here: https://mashable.com/2018/01/31/nicolas-cage-face-swapping-deepfakes/.

[33] https://www.inverse.com/article/40779-fakeapp-reddit-nic-cage-machine-learning

As the examples of deep fakes involving images Nicolas Cage illustrates, deep fake technology opens endless opportunities to use that technology for creative and scientific purposes by students or artists. GANs certainly empowers creators to create new content, and develop new forms of creative expression. In the same vein, deep fakes could be created as a form of parody or satire (e.g., videos, memes, etc.). Accordingly, deep fakes could be seen as a medium which facilitates creative interactions, political debates and forms a constitutive part of free speech. One of the unintended consequences of using deep fakes technology in creative or educational setting is that it could lead to bullying among children at schools.

From the legal perspective, besides invasion to privacy, a number of other fundamental legal doctrines from contract, tort, or property law could be relevant in disputes concerning the legality of creative deep fakes. In addition, creative deep fakes may lead to certain IP-related controversies. More specifically, from the copyright law perspective, it may be questioned whether the creator of a deep fake could claim copyright authorship of the newly created depp fake or whether the use of the original content (one or multiple copyrighted works) amounts to an infringement of copyright and/or image rights. Furthermore, it may be questioned whether the creator of a deep fake could rely one certain doctrines that would exempt from liability. For instance, in the case of copyright infringement, the creator of a deep fake could invoke statutory exemptions such as parody or satire.[34]

In the case of an alleged copyright infringement dispute before common law courts, the creator of deep fakes could rely on the doctrine of fair use to escape liability. More specifically, if the creator of a deep fake is sued before the US courts, the defendant can invoke fair use as an affirmative defence, i.e., after the plaintiff has managed to establish a copyright infringement. The question whether the creator of a deep fake could escape liability will depend on the factual circumstances of the case and whether the alleged infringer can persuade the court that the four factors of the fair analysis are in its favor.[35] First, the defendant will have to show that the newly created deep fake is transformative in nature and that the deep fake is intended to be “used” for morally good purposes. However, if the deep fake is used for commercial purposes, the defendant may have challenges in showing fair use. Second, the fair use doctrine requires to look what is the nature of original work: was it published or not. In the case of deep fakes, especially in cases where deep fakes are based on the multitude of input files, it may be hard to see how this second requirement of the fair use doctrine would play out in a certain case. Third, the defendant in a deep fake case may be successful in showing that the use to create deep fake was minor; and the whole dispute will revolve around the quality and quantity of the original work (or works) used to create deep fake. The alleged infringer may have more luck if only a short snippet of a movie was used; however, if that short snippet was the most notorious scene from a movie, then the defendant may not succeed on this point. Finally, and fourthly, the fair use analysis requires to evaluate the effect on the potential market of the original product. Again, this will depend on the given factual circumstances of the case.

---

[34] See e.g., Art. 5(3)(k) of the InfoSoc Directive.

[35] See *Folsom v. Marsh*, 9 F. Cass 342 (C.C.D. Mass. 1841); 17 U.S. Code S. 107; *Campbell v. Acuff-Rose Music, Inc.*, 510 U.S. 569 (1994); and *Cariou v. Prince*, Docket No. 11-1197-cv (2nd Cir. April 14, 2013).

# IV. The Role of Law in the World of Democratized AI

In the previous chapter, we distinguished found different categories of deep fakes and showed what could be possible moral, ethical and legal issues that could arise in practice. We also tried to address some of the traditional public and private law concepts, theories and doctrines and issues that could be used to deal with specific category of deep fakes. We also tried to illustrate that the novelty of the technologies empowering individuals create deep fakes may raise new issues with regard to the interpretation and application of law. However, we are not of the opinion that the existing legal categories are helpless. Instead, we believe that existing laws will naturally evolve hand-in-hand with changing technologies.

In this chapter we build on the previous analysis and raise some normative questions with regard to the role of platforms through which deep fakes are distributed and the role of state. We inquire whether ethically wrong and socially harmful deep fakes should be controlled by deep fake detecting technologies. Furthermore, we venture into the future and try to predict the role of the law in times when AI becomes democratized.

## (a) The Role of Platforms and the State

When it comes to the problem of controlling those in power, one notable phrase by Plato comes to mind: *Quis custodiet ipsos custodes*?[36] Or, who will watch the watchmen? Suppose that hostile foreign nation leaks one politically detrimental deep faked video on the night before the elections. The video becomes ubiquitous and reaches millions of voters who have not yet made up their minds how to vote. Should platforms be put under certain obligations to control what content is disseminated?

Currently, most of the content distribution platforms such as YouTube, Facebook or Twitch, have numerous legal obligations to control the content. In fact, those platforms do the most advanced technologies to detect immoral, illegal or malicious content and remove it. There are also multiple tools for platform users to spot and notify the platform operator about such content. Since deep fakes are in most cases jarringly realistic and can hardly be distinguished by a naked human eye, both governments and private platform operators have already started developing deep-fake detecting technologies.

Deep fake detection technologies are necessary not only because deep fakes are highly realistic. Such detecting technologies are desirable from the normative and constitutional law point of view. This is so because technological content control measures would be less intrusive than the regulation of speech in general.[37] It goes without saying that outright ban of deep fakes would not be efficient. Nor could such an outright ban pass the constitutional thresholds for regulating free speech. Some countries like Singapore have passed special laws that deal with false statements of facts online that affect the public interest.[38] However, such ex post “censorship” laws are not actually solving the problem.

[36] Plato, *Republic*

[37] Richard L. Hasen, *Deep Fakes, Bots, and Siloed Justices: American Election Law in a Post-Truth World”*, at p. 15.

Therefore, the authors of this article believe that in addition to public and private legal measures, market-driven solutions would be most desirable. Companies running content dissemination platforms have the necessary technical expertise and sufficient resources to develop deep fake detecting technologies. Some deep fake technology companies already indicated that they are aware of ethical duties associated with their businesses. From a technology point of view, it may be argued that deep-fake detecting technologies could lead to the “race-to-the-bottom” situation where the technology used to generate deep fakes is as sophisticated as the technology used to detect them. Therefore, one could suggest that deep fake technology should locked-in within certain government agencies and content dissemination platforms. On the other hand, it may be argued that deep fake detecting technologies should develop as an open source: this could ascertain that there is a common shared standard and that such commonly shared standard is more capable in dealing deep fakes.

## (b) The Fate of Deep Fakes in the World of Democratized AI

We are moving into the world where we will see the democratization of AI: machine learning and AI systems which are currently developed in different industries are going to become even more powerful and automate most of the decision-making process. The democratization of AI means that algorithmic systems will gradually replace manual processes. Currently, private companies and government-funded research tanks are developing machine learning and artificial intelligence systems that generate data sets and working toward (a) increased accuracy (‘you better be right’) and (b) backing up the outputs with evidence (‘how can we make sure that the data transparent’).

Such efforts to democratize AI will have serious implications on how information is aggregated and processed. For instance, fraud detection will become more accurate and transparent. Deep fakes will be only one subset of fraud instances which will be eliminated by highly sophisticated AI systems. Moreover, AI systems will evolve to explain not only certain outcomes, but also indicate reasons why they reach such conclusions.

# V. Concluding Remarks

Rapid developments in the areas of machine learning, data science, and generative adversarial networks prompted the emergence of a new subset of content creation known as deep fakes. Just like many previous technologies (Sony Betamax recorder, virtual reality, or Bitcoin), deep fakes have been initially applied to some illegal or immoral activities. In this paper, we provided a set of four cases to show that deep fakes can be also used for myriad cases that could lead to reduced transaction costs and facilitate new forms of creativity and content creation. The authors anticipate that the ethical and legal implications of deep fakes will be best addressed by the market forces. Even though some regulatory framework to address social, economical and political implications of deep fakes is desirable, the lack of significant technical expertise and slow political processes suggest that such regulatory responses will not be as efficient as market-driven solutions. We, therefore, suggest that the fate of deep fakes will be contingent upon the development of deep fake detecting technologies, and ethical commitments of content distribution platforms to identify malicious content. Furthermore, the democratization of AI systems will inherently provide solutions that help verify the authenticity of deep fakes.

[38] https://www.allenandgledhill.com/sg/publication/articles/11282/protection-from-online-falsehoods-and-manipulation-bill-passed-in-parliament